\documentclass[aps,prmaterials,reprint,superscriptaddress]{revtex4-2}
\usepackage[version=4]{mhchem}
\usepackage{amsmath}
\usepackage{graphicx}
\usepackage{booktabs}
\usepackage{multirow}
\usepackage[T1]{fontenc}
\usepackage{lmodern}
\usepackage{pgffor}
\usepackage{xcolor}
\usepackage[colorlinks=true,linkcolor=blue,citecolor=blue,urlcolor=blue]{hyperref}
\newcommand{\txt}{$2\times2\times2$}
\newcommand{\fxf}{$4\times4\times4$}
\newcommand{\Cs}{CsPbBr$_3$}
\newcommand{\MA}{MAPbBr$_3$}

\begin{document}

\title{Temperature-dependent exciton binding energies of halide
perovskites from first principles}

\author{Kostas Fykouras}
\affiliation{MESA+ Institute for Nanotechnology, University of Twente,
  7522 NB Enschede, The Netherlands}
\author{Linn Leppert}
\email{l.leppert@bham.ac.uk}
\affiliation{School of Metallurgy and Materials, University of Birmingham,
  Edgbaston, Birmingham B15 2TT, United Kingdom}
\affiliation{MESA+ Institute for Nanotechnology, University of Twente,
  7522 NB Enschede, The Netherlands}

\begin{abstract}
How strongly electron-hole pairs --- excitons --- are bound in lead-halide perovskites, and how their binding energy changes with temperature, remains under debate: reported exciton binding energies span a wide range, and depending on how optical spectra are analyzed, experiments find them to increase, remain constant or decrease with temperature. First-principles calculations that include screening of excitons by polar phonons have so far relied on a single, harmonic reference structure, and therefore miss how the large anharmonic fluctuations of these soft materials and, in hybrid perovskites, the motion of the organic cations affect the electronic structure. Here, we compute the band gaps and exciton binding energies of \Cs{} and \MA{} with many-body perturbation theory using the $GW$ and Bethe-Salpeter equation approaches on structures sampled from molecular dynamics with machine-learned force fields, including phonon-screening effects. Once finite-size effects are corrected, the calculated increase of the band gap with temperature agrees well with experiment. For the exciton binding energy, we disentangle three competing contributions: thermally increased carrier effective masses raise it slightly, phonon screening from a static lattice compensates this increase, whereas the screening by thermally occupied phonons leads to a decrease. The resulting binding energies and their temperature dependence fall within the broad range of experimental data and provide a physically grounded reference for its interpretation.
\end{abstract}

\maketitle

Excitons govern the near-edge optical response of semiconductors~\cite{Elliott1957,YuCardona2010}, and their binding energy $E_b$ determines whether photoexcitations dissociate into free carriers, which is central to photovoltaic applications~\cite{green_emergence_2014}. In lead-halide perovskites, where $E_b$ is comparable to the thermal energy at room temperature~\cite{Miyata2015}, its temperature dependence results from competing effects: in contrast to most conventional semiconductors, whose band gaps shrink with increasing temperature~\cite{Varshni1967}, the band gaps of lead-halide perovskites widen~\cite{Gau2024-cy,WolfLee2018,Laysandra2022,McClintock2022,Sestu2015,Wolf2017,Hu2024-zr,Saidi2016}, which is expected to weaken electronic screening and thus to increase $E_b$. At the same time, the soft lattice is dynamically disordered: large-amplitude, anharmonic fluctuations of the lead-halide octahedra can localize charge carriers and modify the band-edge dispersion~\cite{Yaffe2017,Mayers2018,zheng2018structural,Seidl2023}, but how this affects $E_b$ has not been quantified. Both effects may be counteracted by the strongly polar lattice, whose infrared-active phonons screen the electron-hole interaction and reduce $E_b$~\cite{Mahanti1970-kp,Pollmann1977,Kane1978-eb,Even2014,Filip2021-dx}.

Experimentally, neither the magnitude nor the temperature dependence of $E_b$ is settled. For \Cs{}, low-temperature reflection, exciton-exciton scattering emission and transmittance measurements give 18--24~meV~\cite{Shimosako2024-yz}, and magneto-reflectivity combined with two-photon spectroscopy gives 33~meV~\cite{Yakovlev2024-au}. Elliott-model fits~\cite{Elliott1957} of temperature-dependent absorption yield an increase of $E_b$ by about 15~meV between 100 and 300~K~\cite{Gau2024-cy}, whereas a band-fluctuation model that includes disorder and coupling to longitudinal optical (LO) phonons yields a weakly temperature-dependent $E_b$~\cite{Lizarraga2025-yw}. For \MA{}, reported values depend similarly on technique and analysis~\cite{Belsky2023-jo,Droseros2018-wf,Zhevstovskikh2024-ne}. Elliott fits give 36--41~meV, increasing with temperature; because such fits become less reliable as the excitonic resonance broadens, they were complemented by an absorption $f$-sum rule~\cite{Ruf2019}. Elliott analysis between 170 and 290~K finds an approximately linear increase of both the band gap and $E_b$, steeper in the tetragonal than in the cubic phase~\cite{Hu2024-zr}. In contrast, Elliott fits of photocurrent spectra of \MA{} single-crystal microribbons give 39~meV at low temperature and a decrease of $E_b$ at higher temperature~\cite{McClintock2022}. The extracted magnitude and temperature dependence of $E_b$ thus depend sensitively on the spectroscopic method and on the model used for the near-edge absorption.

Computationally, molecular-dynamics (MD) sampling combined with electronic-structure calculations is an established route to the finite-temperature band gaps of halide perovskites, capturing anharmonic fluctuations and structural disorder~\cite{Wiktor2017,Seidl2023,xi2021temperature,li2021ab,zheng2018structural}. The special displacement method offers an alternative that includes anharmonicity and local disorder~\cite{Zacharias2023,Zacharias2026}. Extending it to excitons additionally requires the temperature dependence of the electron-hole interaction and its screening. For MAPbI$_3$, Bokdam \textit{et al.}~\cite{Bokdam2016} combined $GW$ and Bethe-Salpeter equation (BSE) calculations with the finite-temperature polarization from MD and found that the infrared-active phonons are too low in energy to screen the exciton, attributing the reduced $E_b$ at room temperature to polaron formation instead. In contrast, an effective dielectric constant constructed from density functional perturbation theory (DFPT)~\cite{Baroni2001} halved $E_b$~\cite{Umari2018-mq}, an approach extended to other polar semiconductors by Adamska and Umari~\cite{Adamska2021-ps}. Hydrogenic models parameterized by many-body perturbation theory gave 44 and 27~meV for \Cs{} and \MA{}~\cite{Jain2021-nz}, and Filip \textit{et al.}~\cite{Filip2021-dx} showed that purely electronic screening substantially overestimates $E_b$ in polar materials. Alvertis \textit{et al.}~\cite{Alvertis2024} extended this first-principles treatment of phonon screening to finite temperature by including the phonon occupation in the BSE kernel, and Rana \textit{et al.}~\cite{rana2026influence} solved a $GW$/DFPT-parameterized exciton-phonon Hamiltonian non-perturbatively, obtaining 40~meV for \Cs{} at 0~K (33~meV in experiment) and a strong decrease with temperature, to below 20\% of this value at 300~K. Both approaches evaluate the electronic structure and phonons for a single static reference structure, so the effect of large-amplitude anharmonic fluctuations and, in hybrid perovskites such as \MA{}, of cation dynamics on the band edges and the electronic screening is not included.

Here, we compute the temperature dependence of the quasiparticle gap and $E_b$ of \Cs{} and \MA{} from $GW$+BSE calculations on structurally decorrelated snapshots from MD simulations with machine-learned force fields (MLFFs), capturing the effect of anharmonic structural fluctuations on the electronic structure directly. Screening by the polar lattice is added \textit{a posteriori}, through an effective dielectric constant~\cite{Umari2018-mq} and, to account for thermally occupied LO phonons, through a finite-temperature extension of the Fr\"ohlich-hydrogenic model of Filip \textit{et al.}~\cite{Filip2021-dx}, derived from the phonon kernel of Alvertis \textit{et al.}~\cite{Alvertis2024}. We find that the increase of $E_b$ with temperature obtained from electronic screening alone is largely a finite-size artifact and stems from thermally increased carrier masses rather than from electronic screening, and that phonon screening and thermal phonon occupation turn it into a nearly constant or decreasing trend.

\paragraph{Computational approach.}
MD simulations of \Cs{} and \MA{} were performed in the $NpT$ ensemble at eight temperatures between 10 and 400~K for \txt{} (40 and 96 atoms) and \fxf{} (320 and 768 atoms) supercells, using MLFFs trained on the fly with the SCAN functional in \textsc{vasp}~\cite{Kresse1996-ds,Jinnouchi2019-od,Sun2015,Lahnsteiner2018}. From production runs of 100~ps (\Cs{}) and 250~ps (\MA{}), we selected configurations separated by at least three times the longest decorrelation time of the Pb-Br bond lengths and Pb-Br-Pb angles: 13--28 per temperature for the \txt{} cells, with more configurations where the structural fluctuations are larger, and 10 per temperature for the \fxf{} cells. For each \txt{} snapshot, we computed the DFT-PBE band gap, the $G_0W_0$ gap, the electronic dielectric constant $\varepsilon_\infty$ and $E_b$ from the BSE with \textsc{Quantum ESPRESSO} and \textsc{berkeleygw}~\cite{Giannozzi2017,Deslippe2012,barker_spinor_2022}, using a ``patched'' $14\times14\times14$ $\mathbf{k}$-point grid for the BSE~\cite{Alvertis2023}. Spin-orbit coupling was included self-consistently in all DFT, $GW$ and BSE calculations. For the \fxf{} snapshots, only the DFT gap was computed. Further details are in Sec.~S1 of the Supplemental Material~\cite{SM}. Screening by the polar lattice is included through the effective dielectric constant~\cite{Umari2018-mq}
\begin{equation}
\label{Umari_eff}
\varepsilon_{\mathrm{eff}}^{-1}
=
1
+
\frac{2}{\pi}
\int_{0}^{\infty}
\frac{\mathrm{Im}\!\left[\varepsilon^{-1}(\omega)\right]}
{\omega + E_b}
\, d\omega,
\end{equation}
where $\varepsilon(\omega)$ is the ionic-plus-electronic dielectric function, which we obtained from DFPT calculations on 0~K structures. The phonon-screened binding energy $E_b^{\rm scr}$ follows from the intersection of $\varepsilon_{\rm eff}(E_b)$ with BSE curves $E_b(\varepsilon)$ computed for three snapshots per temperature (Sec.~S4). For comparison, we also applied this procedure to wurtzite GaN, for which first-principles phonon-screening results are available~\cite{Alvertis2024} (Sec.~S8).

\begin{figure*}[t]
  \centering
  \includegraphics[width=\textwidth]{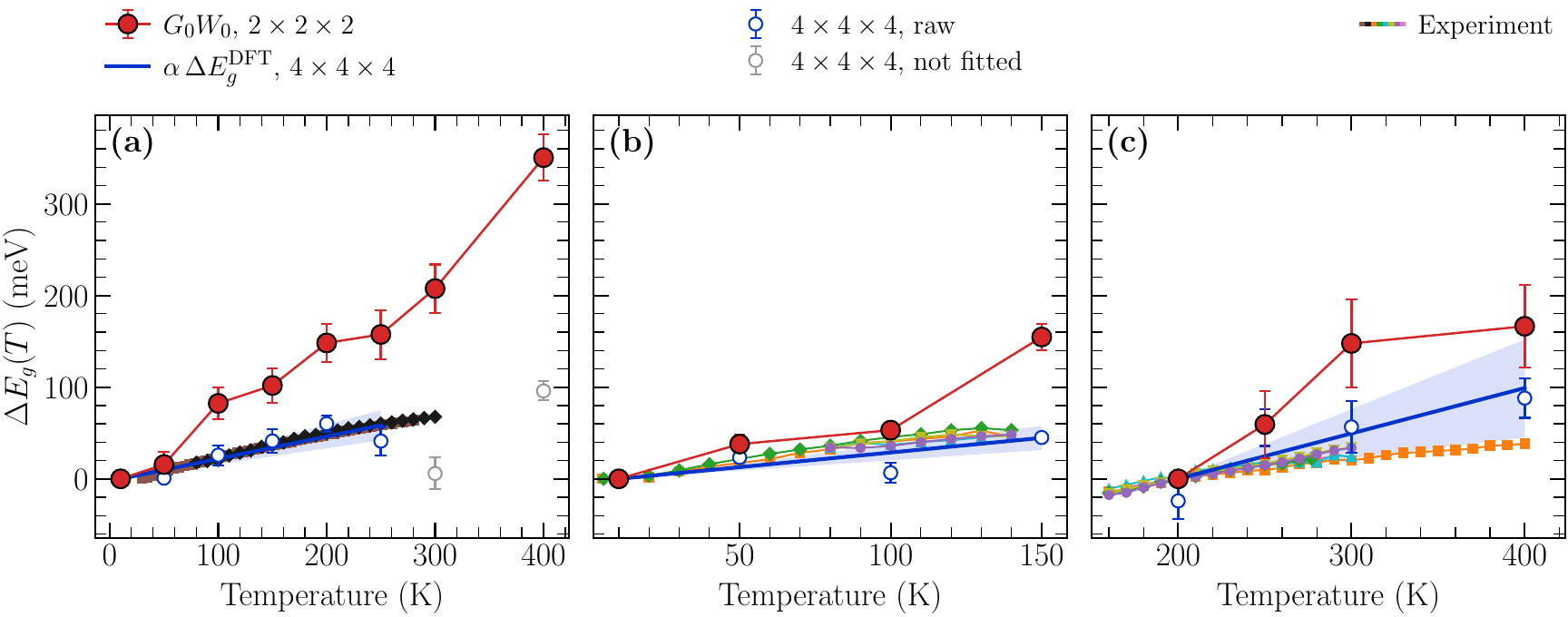}
  \caption{Temperature-induced change of the $G_0W_0$@PBE+SOC band gap, $\Delta E_g(T)$, of (a) \Cs{} and of \MA{} in its (b) low-$T$ and (c) high-$T$ phase, each referenced to its lowest temperature. Red: \txt{} $G_0W_0$ (standard errors of the mean). Blue: \fxf{} estimate from a weighted linear fit of the \fxf{} DFT gaps scaled by $\alpha$; open circles, individual scaled \fxf{} gaps; shaded band, 16--84\% range from the uncertainties of the DFT slope and $\alpha$. Grey: \Cs{} points above the MD transitions, not fitted. Coloured lines: experimental data from Refs.~\cite{Gau2024-cy} (brown), \cite{WolfLee2018} (black), \cite{Laysandra2022} (orange), \cite{Ruf2019} (green), \cite{McClintock2022} (cyan), \cite{Sestu2015} (olive), \cite{Wolf2017} (purple) and \cite{Hu2024-zr} (pink), restricted to $T\leq140$~K (low-$T$) and $T\geq160$~K (high-$T$) for \MA{}. Data sets starting at 80~K are shifted onto Ref.~\cite{Gau2024-cy} (\Cs{}) or onto the average of Refs.~\cite{Ruf2019,Laysandra2022} (\MA{}) at 80~K.}
  \label{fig:Eg}
\end{figure*}

\paragraph{Band gaps.}
Figure~\ref{fig:Eg} shows the change of the $G_0W_0$@PBE+SOC gap, $\Delta E_g(T)$, of \Cs{} and of the low- and high-temperature phases of \MA{}. Because our MD does not reproduce the experimental transition temperatures (Sec.~S1B), each phase is referenced to its lowest temperature and only slopes within a phase are compared. For \Cs{}, we fit 10--250~K, up to the first transition in the \fxf{} MD and well below the experimental one at about 361~K~\cite{Hirotsu1974}. Since one-shot $G_0W_0$ gaps depend on the underlying DFT eigensystem used to construct the zeroth-order single-particle Green's function $G_0$ and screened Coulomb interaction $W_0$~\cite{Leppert2019,PhysRevB.90.245145}, we compare only temperature-induced changes with experiment.

The \txt{} $G_0W_0$ gaps increase with temperature, as in experiment, but with slopes 2--5 times too large (Table~\ref{tab:slopes}). The DFT gaps of the \txt{} cells increase considerably faster with temperature than those of the \fxf{} cells (Sec.~S2). Periodic boundary conditions in a \txt{} cell force every octahedral tilt to repeat with a period of two octahedra, enforcing correlated distortions that exaggerate the thermal opening of the gap. Consistently, the MD transition temperatures shift markedly with supercell size (Sec.~S1B and Ref.~\cite{Fransson2023}). As $GW$ calculations of the \fxf{} cells are prohibitive, we estimate their $G_0W_0$ slopes as $\alpha\,dE_g^{\rm DFT}/dT$, with $\alpha=(dE_g^{GW}/dT)/(dE_g^{\rm DFT}/dT)$ obtained from linear fits to the \txt{} data (Sec.~S2). $\alpha>1$ indicates that the quasiparticle correction reinforces the thermal opening of the DFT gap. The size-corrected slopes (blue lines in Fig.~\ref{fig:Eg}) agree with experiment for \Cs{} and lie within the experimental range for the low-temperature phase of \MA{}. This range partly reflects the temperature intervals measured: data extending to 5~K~\cite{Ruf2019,Laysandra2022} include the zero-point flattening of the gap, which is absent in classical MD, and give 41--45~meV/100~K, whereas data starting at 80~K give 21--27~meV/100~K~\cite{Wolf2017,McClintock2022,Sestu2015}. For the high-temperature phase of \MA{}, the $G_0W_0$ estimate remains above experiment, albeit with a large uncertainty.

\begin{figure*}[t]
  \centering
  \includegraphics[width=\textwidth]{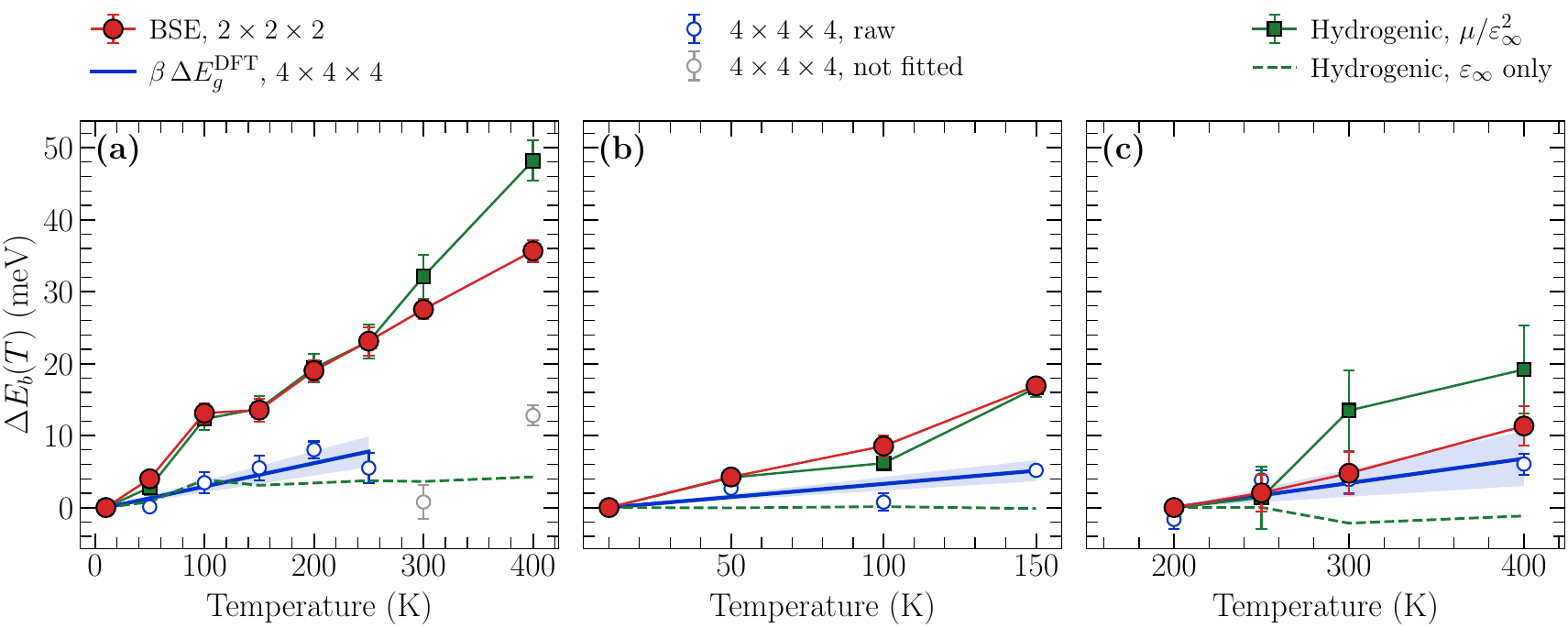}
\caption{Temperature-induced change of the electronically screened exciton binding energy, $\Delta E_b(T)$, of (a) \Cs{} and of \MA{} in its (b) low-$T$ and (c) high-$T$ phase, referenced per phase as in Fig.~\ref{fig:Eg}. Red: \txt{} BSE (standard errors of the mean). Blue: \fxf{} estimate obtained with $\beta$; band and open circles as in Fig.~\ref{fig:Eg}. Green squares: hydrogenic scaling $E_b(T)=E_b(T_{\rm ref})\,[\mu(T)/\mu(T_{\rm ref})]\,[\varepsilon_\infty(T_{\rm ref})/\varepsilon_\infty(T)]^2$ with the $G_0W_0$ reduced masses and dielectric constants of the \txt{} ensembles; error bars from the standard error of $\mu$. Green dashed line: same with $\mu$ fixed at $\mu(T_{\rm ref})$, i.e., the effect of electronic screening alone.}
  \label{fig:Eb}
\end{figure*}

\paragraph{Exciton binding energies.}
The electronically screened $E_b$ of the \txt{} cells, calculated from $G_0W_0$+BSE, increases with temperature in both materials (Fig.~\ref{fig:Eb}, Table~\ref{tab:slopes}), by about 36~meV (\Cs{}) and 29~meV (\MA{}) between 10 and 400~K. Unlike the gap, which drops spuriously by about 170~meV at the MD phase transition of \MA{}, $E_b$ is continuous across it.

To identify the origin of this increase, we use the hydrogenic scaling $E_b=\mu\,\mathrm{Ry}/\varepsilon_\infty^2$, with the reduced mass $\mu$ in units of $m_0$ and Ry $=13.6$~eV, which allows us to separate the temperature dependence of the reduced mass and the electronic screening. For every snapshot, we take $\varepsilon_\infty$ from our $G_0W_0$ calculations and $\mu$ from quadratic tensor fits to the $G_0W_0$ band edges at $\Gamma$ (Sec.~S3). Between 10 and 400~K, $\varepsilon_\infty$ decreases by only 2.4\% for \Cs{} (3.83 to 3.74) and 0.5\% for \MA{} (3.89 to 3.87), contributing at most about 4~meV (dashed green lines in Fig.~\ref{fig:Eb}). In contrast, $\mu$ increases by 22\% (0.095 to 0.115~$m_0$) for \Cs{} between 10 and 250~K and by 20\% (0.100 to 0.119~$m_0$) for \MA{} between 10 and 150~K. Scaling the BSE value at the reference temperature with $\mu(T)$ and $\varepsilon_\infty(T)$ reproduces the BSE increase almost quantitatively in these ranges (23.1 vs 23.1~meV for \Cs{}, 16.6 vs 16.9~meV for \MA{}). The increase of $E_b$ is therefore driven by thermal flattening of the band edges, whereas electronic screening contributes about 16\% for \Cs{} and is negligible for \MA{}. DFT and $G_0W_0$ reduced masses agree within 2\% (Sec.~S3), so this effect is already present at the DFT level and follows the same structural fluctuations as the DFT gap. Temperature-dependent carrier masses have also been obtained with the special displacement method~\cite{Zacharias2026} and from magneto-optics~\cite{Baranowski2024}. At higher temperatures, the model overestimates the BSE increase (48.2 vs 35.7~meV for \Cs{} at 400~K; 19.2 vs 11.3~meV for \MA{} between 200 and 400~K), as the snapshot-to-snapshot spread of $\mu$ reaches 10--14\% and the band edges become anisotropic and non-parabolic.

Because $E_b$ follows the same structural fluctuations, it inherits the finite-size error of the gap. Analogous to $\alpha$, we define $\beta=(dE_b/dT)/(dE_g^{\rm DFT}/dT)$ from the \txt{} data and apply it to the \fxf{} DFT gaps (blue lines in Fig.~\ref{fig:Eb}). The electronically screened $E_b$ of the \fxf{} cells then increases by only 5--8~meV within each phase (Table~\ref{tab:slopes}). These estimates assume that $\alpha$ and $\beta$ are transferable between supercells.

\begin{table}[b]
\caption{\label{tab:slopes}Temperature dependence within each phase: slopes in meV/100~K and changes $\Delta E_b$ in meV over the fitted ranges (\Cs{}: 10--250~K; \MA{}: 10--150~K and 200--400~K). Uncertainties of the \fxf{} estimates span the 16--84\% range. Absolute values are given in Sec.~S7.}
\begin{ruledtabular}
\begin{tabular}{lccc}
 & \Cs{} & \multicolumn{2}{c}{\MA{}}\\
 & & low $T$ & high $T$\\
\hline
\multicolumn{4}{l}{Band gap, $dE_g/dT$}\\
\quad\txt{} $G_0W_0$ & 70.8 & 102.7 & 83.8\\
\quad$\alpha$ & 1.44(20) & 1.47(18) & 1.54(53)\\
\quad\fxf{} estimate & $24.3\!\pm\!6.8$ & $31.9\!\pm\!9.5$ & $49.5\!\pm\!27.0$\\
\quad Experiment & 23.6--24.9 & 21--45 & 21--36\\ \hline
\multicolumn{4}{l}{Electronically screened $E_b$, $dE_b^{\rm el}/dT$}\\
\quad\txt{} BSE & 9 & 12 & 6\\
\quad$\beta$ & 0.193(24) & 0.168(18) & 0.105(39)\\
\quad\fxf{} estimate & $3\!\pm\!1$ & $4\!\pm\!1$ & $3\!\pm\!2$\\ \hline
\multicolumn{4}{l}{$\Delta E_b$ of the \fxf{} estimates}\\
\quad Electronic & $+8$ & $+5$ & $+7$\\
\quad + static lattice & $-1\!\pm\!3$ & $+3\!\pm\!2$ & $+4\!\pm\!6$\\
\quad + phonon occupation & $-18\!\pm\!2$ & $-5\!\pm\!2$ & $-22\!\pm\!4$\footnotemark[1]\\
\end{tabular}
\end{ruledtabular}
\footnotetext[1]{Beyond the validity of the hydrogenic model.}
\end{table}

\paragraph{Phonon screening.}
The MD ensembles capture how thermal fluctuations change the band structure and the electronic screening, but each $GW$ and BSE calculation is performed on a frozen snapshot, in which the electron-hole interaction is screened by the electrons only. The dynamical response of the polar lattice is therefore missing: it screens the electron-hole interaction, which substantially reduces $E_b$ in polar materials~\cite{Umari2018-mq,Filip2021-dx}, and it dresses the carriers into polarons, which renormalizes the band edges and increases the effective masses~\cite{Pollmann1977}. A consistent treatment would require both a frequency-dependent phonon kernel in the BSE and the corresponding electron-phonon self-energy of the carriers, evaluated on the anharmonic ensembles. Existing first-principles implementations of the kernel treat it perturbatively with harmonic phonons of a single structure~\cite{Alvertis2024}, whereas a model exciton-phonon Hamiltonian solved non-perturbatively~\cite{rana2026influence} includes both effects but relies on the same harmonic description.

Here, we apply two \textit{a posteriori} corrections that capture complementary parts of the problem. The effective dielectric constant of Eq.~\eqref{Umari_eff} includes all infrared-active modes and is evaluated self-consistently in $E_b$, but describes a lattice without thermally occupied phonons. A finite-temperature Fr\"ohlich-hydrogenic model includes the thermal occupation of the LO phonon, but only for a single mode and to first order. Neither solves the BSE with a dynamical kernel, and both use harmonic phonons of the 0~K structure. We tested that replacing these by the anharmonic Green-Kubo response of the MD trajectories at 10 and 400~K changes $E_b^{\rm scr}$ by at most 3~meV (Sec.~S5).

\begin{figure*}[t]
  \centering
  \includegraphics[width=\textwidth]{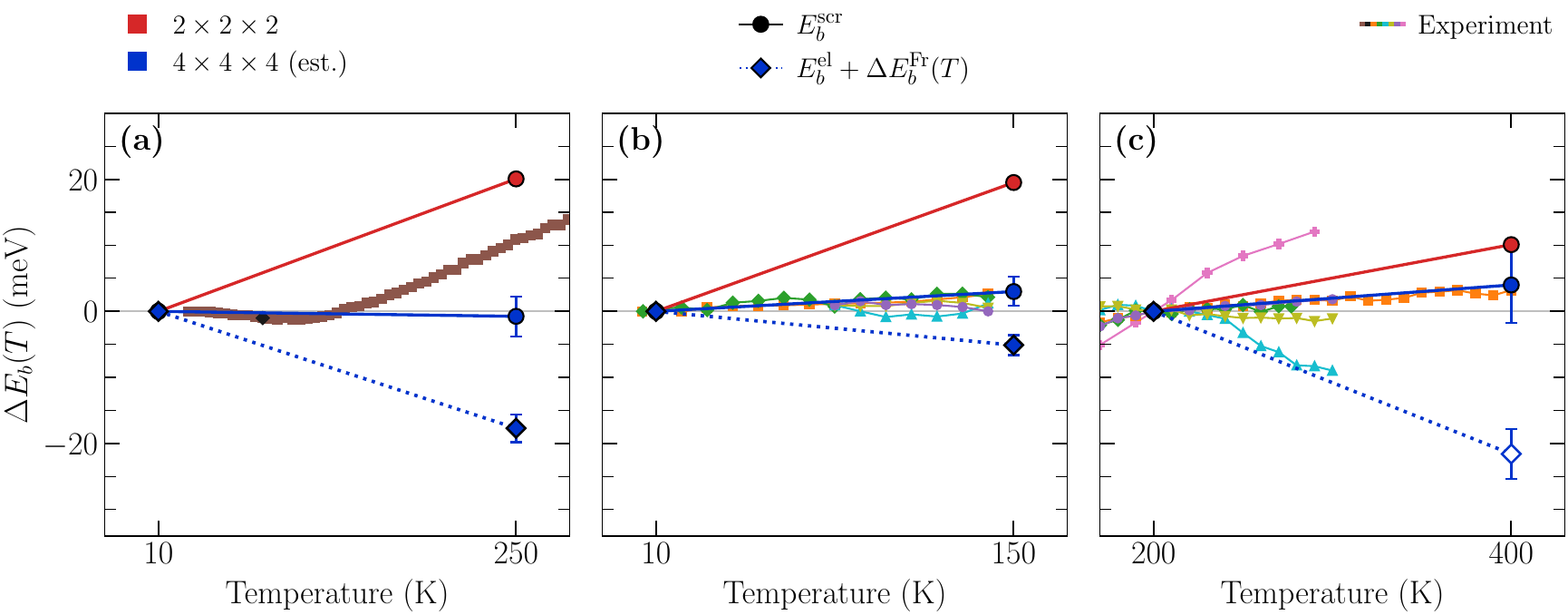}
  \caption{Effect of phonon screening on $\Delta E_b(T)$, referenced per phase as in Fig.~\ref{fig:Eg}. Circles and solid lines: $E_b^{\rm scr}$ for a static lattice from Eq.~\eqref{Umari_eff}, for the \txt{} cells (red) and the \fxf{} estimates (blue). Blue diamonds and dotted lines: \fxf{} estimates including thermally occupied phonons, $E_b^{\rm el}+\Delta E_b^{\rm Fr}(T)$ from Eq.~\eqref{FrT}; the open diamond (400~K) lies outside the validity range of the hydrogenic model. Error bars: 16--84\% range from the slope uncertainty. Coloured lines: experimental data as in Fig.~\ref{fig:Eg}.}
  \label{fig:screening}
\end{figure*}

\paragraph{Static lattice.}
We evaluated the phonon-screening correction at the lowest and highest temperature of each phase (Fig.~\ref{fig:screening}). For the \txt{} cells, this reduces $E_b$ by 20--24~meV, but does not change the increase with temperature. At 10~K, $E_b^{\rm scr}$ is 66~meV for \Cs{}, close to the 58~meV obtained from first-principles phonon screening~\cite{Filip2021-dx}, and 62~meV for \MA{}. Because the correction depends on $E_b$ through $\varepsilon_{\rm eff}(E_b)$, we recalculated it for the \fxf{} estimates by shifting the BSE curves $E_b(\varepsilon)$ to the size-corrected binding energies. As these increase less with temperature, the correction now grows with temperature: from 20 to 28~meV for \Cs{} (10--250~K), from 24 to 26~meV for low-$T$ \MA{} (10--150~K), and from 25 to 28~meV for high-$T$ \MA{} (200--400~K). It thus largely compensates the increase of the electronically screened $E_b$, and $E_b^{\rm scr}$ changes by only $-1$, $+3$ and $+4$~meV within the three phases (Table~\ref{tab:slopes}). Within this static-lattice treatment, the phonon-screened binding energy is therefore nearly temperature independent.

\paragraph{Phonon occupation.}
In the finite-temperature phonon kernel of Ref.~\cite{Alvertis2024}, Eq.~\eqref{Umari_eff} corresponds to spontaneous phonon emission only; thermal occupation adds stimulated emission and absorption, both weighted by the Bose factor $N=[e^{\omega_{\rm LO}/k_BT}-1]^{-1}$, which for the effective LO frequencies of 15--18~meV reaches 1.0 at 250~K (\Cs{}) and 1.4 at 400~K (\MA{}).  Extending the Fr\"ohlich-hydrogenic model of Filip \textit{et al.}~\cite{Filip2021-dx} accordingly (Sec.~S6) gives, for a single dispersionless LO mode and a hydrogenic 1s exciton with $\omega_{\rm LO}<E_b$,
\begin{multline}\label{FrT}
\Delta E_b^{\rm Fr}(T)=-2\,\omega_{\rm LO}\left(1-\frac{\varepsilon_\infty}{\varepsilon_0}\right)\\
\times\big[(N+1)\,f(s_+)+N\,f(s_-)\big],
\end{multline}
with $f(s)=(s+3)/(1+s)^3$ and $s_\pm=\sqrt{1\pm\omega_{\rm LO}/E_b}$. The $s_+$ and $s_-$ terms describe phonon emission and absorption, and for $N=0$ Eq.~\eqref{FrT} reduces to the $T=0$ result of Refs.~\cite{Filip2021-dx,Alvertis2024}. We apply Eq.~\eqref{FrT} to the electronically screened \fxf{} estimates, using $\varepsilon_\infty(T)$ from $G_0W_0$ and, from DFPT, $\varepsilon_0=23.4$ and 25.5 and effective LO frequencies $\omega_{\rm LO}=15.0$ and 18.3~meV, obtained from the loss function $-\mathrm{Im}\,\varepsilon^{-1}(\omega)$, for \Cs{} and \MA{}, respectively (Sec.~S6). The single-mode description is supported by the dominance of one LO mode in the Fr\"ohlich coupling of \Cs{}~\cite{Iaru2021,rana2026influence}.

At 10~K, Eq.~\eqref{FrT} gives $-11$ (\Cs{}) and $-14$~meV (\MA{}), less than the $-20$ and $-24$~meV obtained from $\varepsilon_{\rm eff}$, which includes all infrared-active modes. The correction grows to $-37$~meV at 250~K for \Cs{}, and to $-24$ and $-59$~meV at 150 and 400~K for \MA{}; since $\omega_{\rm LO}\ll E_b$, its occupation-dependent part approaches $-2k_BT(1-\varepsilon_\infty/\varepsilon_0)$ at high temperature. Consequently, $E_b$ decreases with temperature in all three phases (dotted lines in Fig.~\ref{fig:screening}), by 18~meV for \Cs{}, 5~meV for low-$T$ \MA{} and 22~meV for high-$T$ \MA{} (Table~\ref{tab:slopes}); changing $\omega_{\rm LO}$ by $\pm3$~meV alters these changes by at most 2~meV. At 400~K, the correction exceeds half of $E_b^{\rm el}$ and the hydrogenic model no longer reproduces the BSE, so these values are indicative only.

At low temperature, where $N\approx0$, the phonon-screened binding energies of 62--75~meV lie at the upper end of the experimental values. For \Cs{}, they are about twice the 20--35~meV from absorption, reflectance and magneto-optics~\cite{Gau2024-cy,Shimosako2024-yz,Yakovlev2024-au}, but close to the 60~meV of Wolf and Lee~\cite{WolfLee2018}, and comparable to the 58~meV from perturbative phonon screening~\cite{Filip2021-dx}, though larger than the 40~meV from the non-perturbative treatment of Rana \textit{et al.}~\cite{rana2026influence}. For \MA{}, reported values range from about 30~meV~\cite{Laysandra2022,Ruf2019,McClintock2022} to 60~meV~\cite{Sestu2015,Wolf2017} and 85~meV~\cite{Hu2024-zr}. The measured temperature dependence is equally unsettled: depending on how the near-edge absorption is analyzed, $E_b$ is found to increase~\cite{Gau2024-cy,Ruf2019,Hu2024-zr}, to remain nearly constant~\cite{Sestu2015,Lizarraga2025-yw}, or to decrease at high temperature~\cite{McClintock2022} (Fig.~\ref{fig:screening}). Our results span the same range: the static-lattice treatment gives a nearly constant $E_b$, and including the phonon occupation turns it into a decrease, as also predicted, more strongly, by Rana \textit{et al.}~\cite{rana2026influence}. Because the occupation term is a first-order, single-mode estimate that grows linearly with $N$, whereas a non-perturbative treatment resums it to $E_b(0)/(1+AN)$~\cite{rana2026influence}, it likely overestimates the thermal reduction once it becomes a sizeable fraction of $E_b$. The two treatments should therefore be regarded as limiting cases, and a quantitative description requires a non-perturbative treatment of exciton-phonon coupling~\cite{rana2026influence}.

\paragraph{Conclusions.}
To our knowledge, this is the first calculation of temperature-dependent exciton binding energies in halide perovskites from $GW$+BSE on anharmonic MD ensembles. Because anharmonic lattice fluctuations, including thermal expansion, enter the electronic structure directly, their effect on $E_b$, through the reduced masses and the electronic screening, can be separated from that of phonon screening, which we add at successively more complete levels of approximation.

This decomposition shows that the temperature dependence of $E_b$ in \Cs{} and \MA{} results from a near-cancellation. Electronic screening alone is nearly temperature independent. Instead, thermally increased reduced masses raise $E_b$, by only 5--8~meV per phase once the finite-size effects that dominate small supercells are removed, which also brings the band-gap slopes into agreement with experiment. Phonon screening from a static lattice compensates this increase, so that $E_b$ becomes nearly temperature independent, whereas thermally occupied LO phonons turn it into a decrease of 5--22~meV per phase. The experimental trends span a similar range, most likely reflecting how the Elliott model is applied to the near-edge absorption rather than different physics. Our results cannot decide between these analyses, but they constrain their input: the size-corrected band-gap slopes agree with experiment and can fix $E_g(T)$, which Elliott fits otherwise determine jointly with $E_b$, and the reduced mass increases by about 20\% within the low-temperature range of each material while the band edges become increasingly non-parabolic, effects that analyses assuming a constant, parabolic reduced mass will misattribute to $E_b$.

A predictive description, finally, requires the frequency-dependent phonon kernel, including phonon occupation and treated beyond first order, to be evaluated on the same anharmonic ensembles that determine the electronic structure, together with the polaronic renormalization of the carriers and its partial cancellation by polaronic interference~\cite{Alvertis2024,rana2026influence}. Polaron formation and self-trapping in the excited state lie beyond linear response and require excited-state molecular dynamics with BSE forces and nonadiabatic couplings~\cite{Dai2024}. Combined with larger supercells, or with transferable models of the size dependence such as the $\alpha$ and $\beta$ scalings introduced here, and with quantum nuclear effects, the present framework provides the starting point for such calculations.

\begin{acknowledgments}
We thank A. M. Alvertis for discussions. The authors acknowledge funding from the Dutch Research Council (NWO) under grant numbers OCENW.M20.337 and VI.Vidi.223.072, and computational resources provided by the Dutch National Supercomputing Center Snellius supported by the SURF cooperative.
\end{acknowledgments}


\bibliography{references}

\clearpage
\onecolumngrid
\pdfximage{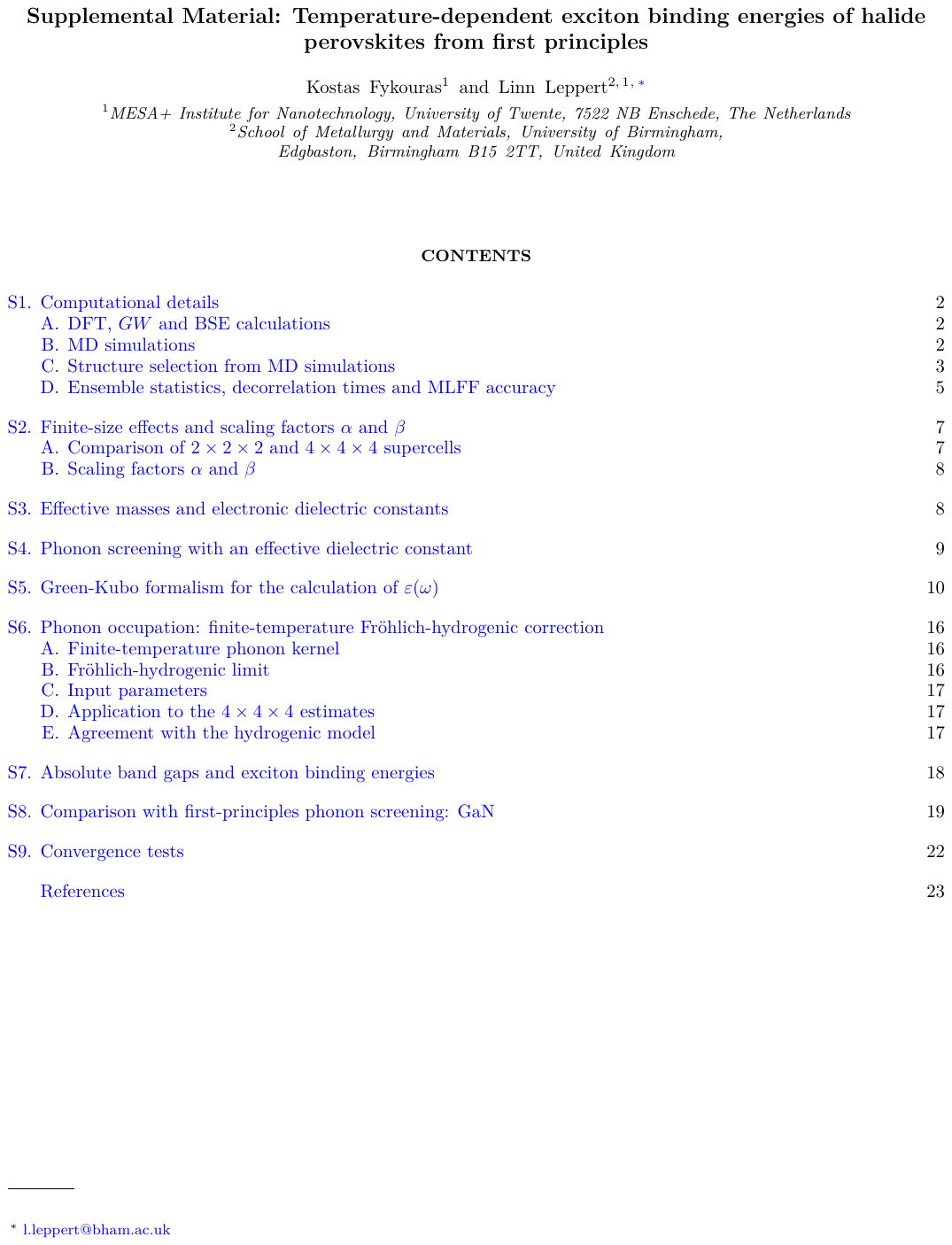}\edef\smpages{\the\pdflastximagepages}
\foreach \p in {1,...,\smpages}{%
  \clearpage\thispagestyle{empty}%
  \vspace*{-\topskip}\vspace*{-\headsep}\vspace*{-\headheight}%
  \noindent\hspace*{-\oddsidemargin}\hspace*{-1in}\hspace*{-\hoffset}%
  \makebox[0pt][l]{\raisebox{-\height}[0pt][0pt]{%
    \includegraphics[page=\p,width=\paperwidth,height=\paperheight]{SM.pdf}}}%
}

\end{document}